\documentclass[aps,prl,reprint,superscriptaddress,longbibliography,nofootinbib,floatfix]{revtex4-2}
\usepackage{amsmath,amssymb,bm,graphicx,booktabs}
\usepackage[colorlinks=true,linkcolor=blue,citecolor=blue,urlcolor=blue]{hyperref}
\newcommand{\E}{\mathbb{E}}
\newcommand{\tr}{\operatorname{Tr}}
\newcommand{\dd}{\mathrm{d}}

\newcommand{\ii}{\mathrm{i}}
\newcommand{\norm}[1]{\left\lVert#1\right\rVert}
\begin{document}
\title{Strong Mpemba effect in quantum scrambling}
\author{Lei Pan}
\email{panlei@nankai.edu.cn}
\affiliation{School of Physics, Nankai University, Tianjin 300071, China}
%\date{December 5, 2026}
\begin{abstract}
We show that quantum scrambling supports a strong quantum Mpemba effect (sQME) in equilibrium out-of-time-order correlators. For a common partial-parity insertion, two local probes generate correlations whose initial ordering reverses as the initially larger signal acquires the faster asymptotic decay rate. Parity separates the probe inputs into invariant sectors of the doubled dynamics, while the evolution within these sectors determines the reversal. Exact equations for Brownian spins and random matching circuits establish finite-time crossings and a criterion for their stability. In Sachdev--Ye--Kitaev models, a quadratic identity between elementary fermionic probes fixes a factor-of-two rate relation for Brownian, static, and fixed Floquet interactions. Both probes undergo operator growth, and the crossing time and signal remain finite in the thermodynamic limit. These results identify equilibrium correlation functions as a setting for strong Mpemba relaxation and relate its observable acceleration to the symmetry and size distribution of growing operators.
\end{abstract}
\maketitle

\textit{Introduction.}---Quantum scrambling transfers the weight of a local operator into increasingly complex many-body components, linking information dynamics to thermalization and quantum chaos~\cite{MSS2016,Roberts2018,QiStreicher2019,ZhangReview2022}. The out-of-time-order correlator, denoted OTOC, resolves this redistribution through the sensitivity of an evolving operator to a specified probe. Its relation to operator size has enabled controlled descriptions in random circuits, Brownian models, and Sachdev--Ye--Kitaev (SYK) systems~\cite{Nahum2018,FisherCircuits2023,AresCircuits2025,Agarwal2022,ZhangGu2023,Xu2025}, while effective theories connect early growth to the developing distribution of many-body weight~\cite{LiuZhang2024,ZhangBrownian2023}. This connection makes the probe dependence of an OTOC a natural means of selecting the dynamical channels through which operator memory decays.

The Mpemba effect gives this selection a physical consequence when a system initially farther from equilibrium approaches it faster. Spectral theories express the effect through the weights of relaxation modes~\cite{Lu2017,Klich2019}, and eliminating the leading mode produces a strong quantum Mpemba effect (sQME) with unequal asymptotic decay rates~\cite{Carollo2021,Kochsiek2022,Beato2026}. Quantum realizations encompass open-system relaxation~\cite{Nava2024,Strachan2025,Caceffo2024}, dynamical symmetry restoration in interacting chains and random circuits~\cite{Ares2023,Murciano2024,Rylands2024,LiuCircuits2024,Turkeshi2025}, and exact mode selection in dissipative spin systems~\cite{WeiCritical2026,Wei2026,XuRydberg2026}. Thermodynamic and resource-theoretic formulations further organize these acceleration mechanisms~\cite{Moroder2024,Vu2025,Summer2026}, while experiments connect them to measurable relaxation trajectories~\cite{Joshi2024,Shapira2024,ZhangExperiment2025}. Together these developments motivate the use of symmetry and spectral weight to control anomalous quantum relaxation~\cite{AresReview2025}.

An equilibrium OTOC provides a comparison in which the physical state stays fixed and the input $V\otimes V$ selects the participating channels of a doubled evolution. Replicated descriptions already connect operator memory to other quantum-information observables~\cite{ZhangReview2022,WangReplica2024,ZhangMagic2026}, while coherent many-body relaxation exhibits Mpemba reversals under Hamiltonian and Floquet evolution~\cite{Bhore2025}. Recent work connects the corresponding modal description to Ruelle--Pollicott resonances~\cite{YamashikaResonances2026}. A common readout and two local probes provide an equilibrium comparison with a finite initial separation, a dynamical crossing, and distinct asymptotic decay rates. The ordering of the initial signals together with the symmetry-selected dynamics determines the sQME.

In this Letter, we establish this mechanism for Brownian spins, random matching circuits, and SYK interactions with Brownian, static, or fixed periodic couplings. Exact spin dynamics identifies an anisotropy-controlled sQME region, and a general rate criterion explains its persistence under variations of the closed evolution. For SYK, elementary fermionic probes obey a quadratic identity that fixes their rate ratio and connects the reversal to the growth of two operator roots. The crossings occur at finite times and finite signals in the thermodynamic limit, while both probe families exhibit scrambling. 

\textit{Brownian spins and the OTOC protocol.}---Consider $N$ spins with $X_j=\sigma_j^x$, $Y_j=\sigma_j^y$, and $Z_j=\sigma_j^z$, labeled by $j=0,\ldots,N-1$. Their all-to-all Hamiltonian is
\begin{equation}
 H(t)=\sum_{i<j}\left[\sum_{a,b=x,y}J_{ij}^{ab}(t)\sigma_i^a\sigma_j^b
 +J_{ij}^{zz}(t)Z_iZ_j\right].
 \label{eq:spinH}
\end{equation}
The real Gaussian couplings are independent and have zero mean. Each transverse component has covariance $\kappa\delta(t-t')/[4(N-1)]$, and the $zz$ component has $\beta$ times this covariance, with $\beta\ge0$. The total parity $\Pi=\prod_jZ_j$ is conserved in each realization. We measure the partial parity $W=\prod_{j=0}^{K-1}Z_j$ against the single-site probes $V_{A,j}=Z_j$ and $V_{B,j}=X_j$. At $\rho=I/2^N$, define
\begin{equation}
 F_\alpha(t)=\lim_{N\to\infty}\frac1N\sum_{j=0}^{N-1}
 \E\tr[\rho W(t)V_{\alpha,j}W(t)V_{\alpha,j}],
 \label{eq:otoc}
\end{equation}
where $W(t)=U^\dagger(t)WU(t)$ and $\E$ denotes the ensemble average. We hold the support fraction $r=K/N$ fixed in $(0,1/2)$ and write $x=1-2r$, taking the thermodynamic limit before studying the long-time decay. The common insertion therefore samples a finite fraction of sites while both probes act on one site. Initially $F_A(0)=1$ and $F_B(0)=x$. Both correlators remain positive and approach zero, so $D_\alpha=F_\alpha$ measures their distance from the common scrambled value. We call the reversal strong when the asymptotic decay rates $\lambda_\alpha=-\lim_{t\to\infty}t^{-1}\log F_\alpha(t)$ satisfy $\lambda_A>\lambda_B>0$. The initially larger distance then decays faster, with $F_A/F_B\to0$ and an initial separation $2r$ that remains finite as the system grows.

\begin{figure}[t]
\includegraphics[width=\columnwidth]{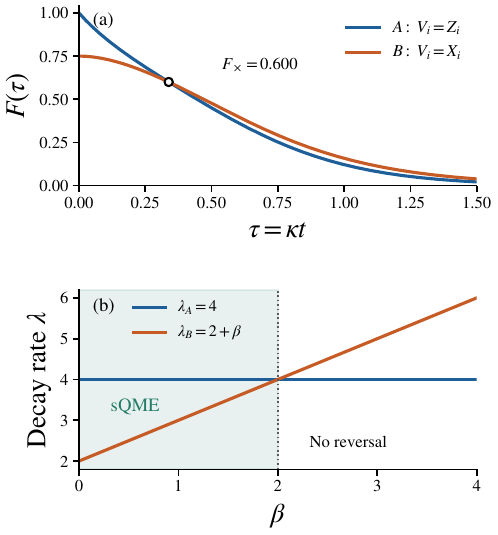}
\caption{Strong quantum Mpemba effect (sQME) in the Brownian spin model. (a) The common partial parity covers $r=1/8$ of the spins and the local probes are $Z_j$ and $X_j$, with $\beta=1$. The crossing occurs at $\tau_\times\simeq0.338$ with common value $F_\times\simeq0.600$. (b) The exact asymptotic decay rates delimit the sQME region $0\le\beta<2$, while parity is conserved throughout the parameter range.}
\label{fig:spin}
\end{figure}

Expanding $W(t)$ in Pauli strings maps the Brownian average to a classical process for their populations. The exact finite-$N$ generator acts on the numbers of longitudinal and transverse factors. Taking the thermodynamic limit yields, in $\tau=\kappa t$,
\begin{equation}
 \dot F_A=-4(F_A-F_B^2),\quad
 \dot F_B=-(2+\beta)(1-F_A)F_B.
 \label{eq:spinode}
\end{equation}
Figure~\ref{fig:spin}(a) shows the resulting reversal for ordinary Pauli probes. The asymptotic decay rates per $\tau$ are $(\lambda_A,\lambda_B)=(4,2+\beta)$. The additional factor proportional to $\tau$ at $\beta=0$ preserves this rate ordering, so the entire interval $0\le\beta<2$ supports an sQME for every fixed support fraction $0<r<1/2$. At a crossing $F_A=F_B=s$, the derivative of their difference is $(\beta-2)s(1-s)$, which establishes uniqueness of the crossing in this interval. Increasing $\beta$ brings the two rates together at $\beta=2$ and reverses their hierarchy above it [Fig.~\ref{fig:spin}(b)]. The boundary is independent of $r$, even though parity is conserved on both sides.

\textit{Symmetry selection and finite gates.}---The channel structure follows from a two-copy representation. Write the noisy Hamiltonian as $H(t)=\sum_\mu\xi_\mu(t)P_\mu$, with covariance $\E\xi_\mu(t)\xi_\nu(t')=v_\mu\delta_{\mu\nu}\delta(t-t')$. The averaged doubled evolution has generator
\[
 \mathcal L_2(Q)=-\frac12\sum_\mu v_\mu
 [A_\mu,[A_\mu,Q]],\quad A_\mu=P_\mu\otimes I+I\otimes P_\mu.
\]
Trace cyclicity and the Hilbert-Schmidt self-adjointness of the Brownian generator give $F_{\alpha,N}=\tr_2[M_We^{t\mathcal L_2}R_\alpha]$, with $R_\alpha=N^{-1}\sum_jV_{\alpha,j}\otimes V_{\alpha,j}$ and $M_W=(W\otimes W)S_{12}/2^N$, where $S_{12}$ exchanges the copies. A mode contributes through the product of its input and readout overlaps. Conjugation by $\Pi$ on the first copy commutes with $\mathcal L_2$ and assigns eigenvalues $+1$ and $-1$ to $R_A$ and $R_B$, respectively, placing the inputs in separate invariant sectors. In the thermodynamic limit, factorization converts this linear doubled evolution into Eq.~\eqref{eq:spinode}, whose quadratic term couples two odd-sector contributions to the even sector. Starting from $F_A(0)>F_B(0)$, this coupled dynamics produces the crossing and the faster decay of $F_A$ throughout $\beta<2$. Parity determines the allowed channels, while their dynamics and the initial ordering establish the sQME.

The same reasoning gives a criterion beyond the particular spin coefficients. Consider positive solutions approaching zero under $A'=-\alpha A+uB^2$ and $B'=-\mu B+vAB$, with $\alpha,\mu,u>0$ and finite real $v$. Their asymptotic decay rates are $\lambda_A=\min(\alpha,2\mu)$ and $\lambda_B=\mu$, with an additional factor of time when $\alpha=2\mu$~\cite{Supplement}. For $A(0)>B(0)$, the open condition $\alpha>\mu$ therefore yields an sQME. This criterion identifies the rate hierarchy that persists when the coefficients vary within this positive, mixing class, and Eq.~\eqref{eq:spinode} realizes its boundary at $\beta=2$.

\begin{figure}[t]
\includegraphics[width=\columnwidth]{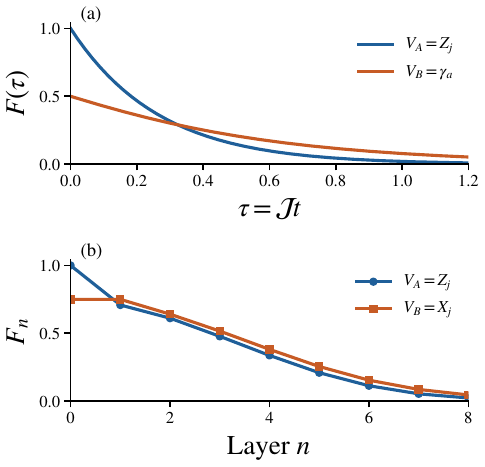}
\caption{Analytical realizations with elementary probes. (a) In Brownian SYK$_4$ at $r=1/4$, the $Z_j$ and $\gamma_a$ correlators cross at $\tau_\times\simeq0.323$ with $F_\times\simeq0.289$. (b) In the random matching circuit at $r=1/8$, the $Z_j$ and $X_j$ curves reverse their order after the first layer. Points mark integer layers and connecting segments guide the eye.}
\label{fig:benchmarks}
\end{figure}

A finite-gate implementation uses an even number of spins and a uniformly sampled perfect matching at each layer. On every matched pair, the unitary is $U_+\oplus U_-$, with independent Haar-distributed $U(2)$ matrices in the even- and odd-parity sectors. Gates and matchings are refreshed between layers. With the same partial parity and local Pauli probes, the exact map in the thermodynamic limit is
\begin{equation}
 F_{A,n+1}=\frac{F_{A,n}+2F_{B,n}^2}{3},\qquad
 F_{B,n+1}=\frac{1+F_{A,n}}2F_{B,n}.
 \label{eq:circuit}
\end{equation}
The asymptotic rates per layer are $\ln3$ and $\ln2$. A persistent ordering reversal occurs for every fixed $0<r<1/2$. At $r=1/8$, it occurs after one layer, with $(F_{A,1},F_{B,1})=(17/24,3/4)$ [Fig.~\ref{fig:benchmarks}(b)]. Both the spin generator and circuit transfer matrix have been independently evaluated at finite sizes, and their leading observable decay branches approach these limiting rates~\cite{Supplement}. The single-site Pauli probes therefore connect the reversal to symmetry and interaction strength through the same physical readout.

\textit{Fermionic probes in Brownian SYK.}---For $M=2N$ Majoranas, use $\{\gamma_a,\gamma_b\}=2\delta_{ab}$ and $Z_j=-\ii\gamma_{2j}\gamma_{2j+1}$, with $a=0,\ldots,M-1$. The quartic SYK Hamiltonian is
\begin{equation}
 H(t)=\sum_{|I|=4}J_I(t)\Gamma_I,\qquad
 \Gamma_I=-\gamma_{i_1}\gamma_{i_2}\gamma_{i_3}\gamma_{i_4},
 \label{eq:sykH}
\end{equation}
where $I=(i_1<i_2<i_3<i_4)$~\cite{SY1993,MS2016}. We keep $W=\prod_{j<K}Z_j$ and $\rho=I/2^N$. We compare $V_{A,j}=Z_j$, averaged over the $N$ pairs, with $V_{B,a}=\gamma_a$, averaged over all $M$ labels. These elementary fermionic probes again give $(F_A,F_B)=(1,x)$ initially, with locality defined on the fermionic degrees of freedom and $r$ specifying the support of $W$. For Brownian couplings, define the combinatorial factor
\[
 \mathcal C_M=\binom{M-1}{3}=\frac{(M-1)(M-2)(M-3)}6
\]
and take
\[
 \E[J_I(t)J_{I'}(t')]=\frac{\mathcal J}{2\mathcal C_M}
 \delta_{II'}\delta(t-t').
\] In $\tau=\mathcal Jt$, the operator-growth process replaces one Majorana by three with rate 2 and has return amplitude $G=e^{-\tau}$, so the branching equation gives
\begin{equation}
 F_B=\frac{x e^{-2\tau}}{\sqrt{1-x^2+x^2e^{-4\tau}}},\qquad
 F_A=F_B^2+(1-x^2)e^{-4\tau}.
 \label{eq:brownian}
\end{equation}
The asymptotic decay rates are $4$ and $2$, and the reversal has finite contrast [Fig.~\ref{fig:benchmarks}(a)]. The respective mean sizes grow as $2e^{4\tau}$ and $e^{4\tau}$ before finite-size saturation. The probes consequently share an early growth exponent while exhibiting different asymptotic decay rates. Exact marked-label evolution for $M$ up to $2048$ confirms convergence to Eq.~\eqref{eq:brownian}. Together with the spin data, the size dependence of the crossing time and maximum reversed contrast approaches finite, nonzero limits~\cite{Supplement}.

\textit{Static interactions and periodic driving.}---The fermionic construction also admits coherent temporal correlations. Draw three independent static Hamiltonians $H_\mu$ of the form~\eqref{eq:sykH}, with Gaussian coupling variance $1/(4\mathcal C_M)$. The choice $H=H_0$ describes static SYK$_4$. For periodic evolution, set
\begin{equation}
 H_a(t)=\sqrt{1-a^2}H_0+a\cos(\Omega t)H_1+a\sin(\Omega t)H_2.
 \label{eq:drive}
\end{equation}
Here $0\le a\le1$ and $\Omega>0$, and all coupling tensors are sampled once. The same Floquet unitary $U_F$ then repeats with period $T=2\pi/\Omega$, supplying a fixed interacting drive~\cite{Kuhlenkamp2020}. The stationary covariance is $C_a(u)=1-a^2+a^2\cos(\Omega u)$, which recovers the static ensemble at $a=0$ and fixes the short-time return curvature to $G''(0)=-1$.

To determine the OTOCs, expand $O_a(t)=U^\dagger(t)\gamma_aU(t)$ as $O_a(t)=\sum_Sc_{a,S}(t)\Gamma_S$. The Hermitian Majorana strings obey $\tr(\rho\Gamma_S\Gamma_{S'})=\delta_{SS'}$. The size-generating kernel is
\[
 f_x(t_1,t_2)=\lim_{M\to\infty}\frac1M
 \sum_{a=0}^{M-1}\sum_S x^{|S|}
 \E[c_{a,S}(t_1)c_{a,S}(t_2)],
\]
where $S$ runs over ordered subsets of the Majorana labels and the coefficients $c_{a,S}$ are real. At equal times, it reads $F_B(t)=\sum_sP_s(t)x^s$, where $P_s$ is the normalized size distribution. The return function is $G(t)=\lim_{M\to\infty}M^{-1}\sum_a\E\tr[\rho O_a(t)\gamma_a]$. The large-$M$ dressed-growth expansion~\cite{Roberts2018,QiStreicher2019,ZhangGu2023} yields
\begin{align}
 G'&=-G*(C_aG^3),\qquad G(0)=1,\nonumber\\
 f_x(t_1,t_2)&=xG(t_1)G(t_2)\nonumber\\
 &\quad+\int_0^{t_1}\!\dd u\int_0^{t_2}\!\dd v\,
 G(t_1-u)G(t_2-v)\nonumber\\[-2pt]
 &\hspace{29mm}\times C_a(u-v)f_x(u,v)^3,
 \label{eq:kb}
\end{align}
with causal convolution $*$. The first term describes the original root, while the integral combines three daughter overlaps created by the first interaction, keeping the temporal covariance explicit in both the static and periodically driven systems. The bilinear probe has two roots whose growth histories factorize at fixed time in the large-$M$ limit. Their labels belong to the same site, so both are inside the support of $W$ or both are outside. The return contribution records whether a root started inside or outside the support of $W$. Averaging the two conditional memories over these site populations gives
\begin{equation}
 \begin{gathered}
 F_A=r[F_B-(1+x)G^2]^2+(1-r)[F_B+(1-x)G^2]^2\\
 \phantom{F_A}=F_B^2+(1-x^2)G^4,\qquad
 F_B^2\le F_A\le x^{-2}F_B^2.
 \end{gathered}
 \label{eq:squeeze}
\end{equation}
The last inequality follows from positivity of the Gram kernel, which implies $F_B\ge xG^2$. Physically, the bilinear encodes the product of two root memories together with the correlation of their initial locations. The quadratic bounds hold throughout the evolution in the thermodynamic limit and yield the exact asymptotic rate relation $\lambda_A=2\lambda_B$ whenever $\lambda_B>0$.

\begin{figure}[t]
\includegraphics[width=\columnwidth]{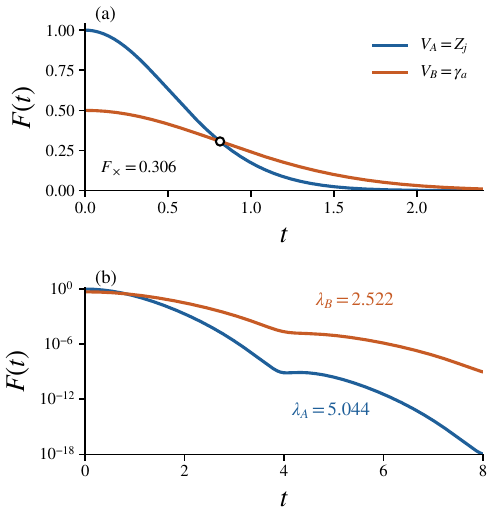}
\caption{Static SYK$_4$ with $r=1/4$, $V_A=Z_j$, and $V_B=\gamma_a$. (a) The initial separation is $1/2$, and the crossing occurs at $t\simeq0.814$ with $F_\times\simeq0.306$. The maximum reversed contrast is about $0.091$. (b) The asymptotic decay rates are $\lambda_A\simeq5.044$ and $\lambda_B\simeq2.522$, with coherent modulation. The trajectories are computed with step size $h=0.00625$, with convergence and spectral bounds given in Ref.~\cite{Supplement}.}
\label{fig:static}
\end{figure}

\begin{figure}[t]
\includegraphics[width=\columnwidth]{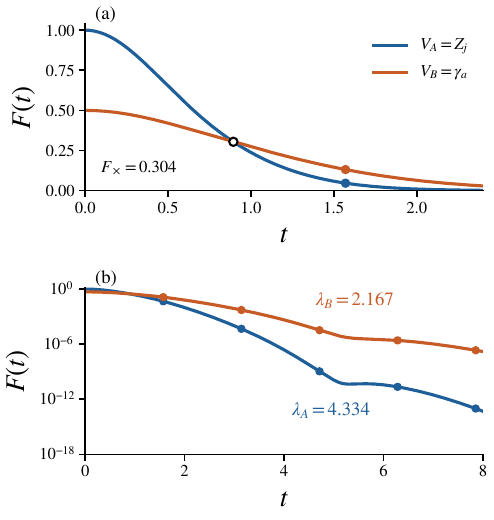}
\caption{Fixed Floquet SYK$_4$ for $a=1/2$, $\Omega=4$, and $r=1/4$. (a) The OTOCs cross at $t\simeq0.894$, with $F_\times\simeq0.304$. At the first period, they reach approximately $0.046$ and $0.131$. (b) The asymptotic decay rates are $\lambda_A\simeq4.334$ and $\lambda_B\simeq2.167$. Symbols indicate repeated applications of the same $U_F$, and the displayed rates per unit time are converted to rates per period by multiplying by $T$.}
\label{fig:floquet}
\end{figure}

Exponential mixing and the leading resonances of $G$ determine the positive asymptotic decay rates. In particular, the first branching generation supplies $F_B\ge xG^2+x^3G'^2$. A renewal estimate gives exponential mixing, and a conjugate pair of return poles $-\nu\pm\ii\omega$ then yields positive bounds $c_-e^{-2\nu t}\le F_B(t)\le c_+e^{-2\nu t}$ at late times. The derivative contribution maintains the lower bound through the oscillatory zeros of $G$. Consequently $\lambda_B=2\nu$ and $\lambda_A=4\nu$. We validate these return-function resonances for static SYK and for the drive $a=1/2$, $\Omega=4$ using global bounds on the residual and interval enclosures~\cite{Johansson2017,Supplement}. The trajectories in Figs.~\ref{fig:static} and \ref{fig:floquet} confirm these rates in the thermodynamic limit. The relation extends throughout $0<r<1/2$ via the size-generating function. For $x>x_0$, concavity gives $F_B(x,t)\le F_B(x_0,t)^{\log x/\log x_0}$, while smaller $x$ is controlled by monotonicity. A positive decay estimate at one $x_0$ therefore extends to every fixed interior value. The nonlinear equation~\eqref{eq:kb} sharpens this estimate to the same asymptotic decay rate $2\nu$. The support fraction adjusts the initial contrast and the crossover while preserving the asymptotic rate ratio.

\textit{Scrambling and observable acceleration.}---At $r=1/4$, the coherent SYK curves reverse at an OTOC of order $0.3$, and $F_B-F_A$ reaches nearly $0.1$. A useful measure of the acceleration is the sustained threshold time $t_\alpha(\epsilon)$ after which $F_\alpha$ stays below $\epsilon$. Equation~\eqref{eq:squeeze} gives $t_B(\sqrt\epsilon)\le t_A(\epsilon)\le t_B(x\sqrt\epsilon)$, hence $t_A/t_B\to1/2$ as $\epsilon\to0$. At the first strobe of the fixed drive, $F_A(T)<0.1<F_B(T)$, giving a finite-precision comparison within one period. Both probe families participate in scrambling, as differentiation of $f_x$ at $x=1$ yields the mean-size growth of $m_B$ and two-root factorization gives $m_A=2m_B$. They share a positive growth exponent in each coherent model, connecting their different late decay rates to a common regime of operator growth. Finite-size Floquet calculations independently show both local seeds growing toward extensive operator size, together with quasienergy statistics characteristic of the unitary random-matrix class~\cite{Atas2013,You2017,Supplement}. The extensive insertion probes the generating function of the low-size weights and reveals their ordering at times independent of system size, while growth to system-size support follows the logarithmic scrambling scale. Equal early growth exponents therefore coexist with a hierarchy of asymptotic decay rates.

We have established an sQME for equilibrium OTOCs across Brownian spins, random matching circuits, and Brownian, static, and periodically driven SYK interactions. Parity selects the participating sectors, and their dynamical rates set the direction of the acceleration. The spin model gives an exact parameter boundary, while the fermionic protocol yields a quadratic identity linking the two correlators and a robust factor-of-two rate relation. The resulting spectral description of operator memory motivates experimental measurements using collective parity insertions and local probes in quantum simulators~\cite{Gaerttner2017}.

\textit{Note added.}---We became aware of recent work by Chen~\cite{Chen2026} reporting a scrambling-related Mpemba reversal in mutual information for initially entangled antipodal pairs, with analytical random-circuit results and numerical evidence in a chaotic Ising chain.

\textit{Acknowledgments.}---The author thanks Pengfei Zhang for insightful discussions and valuable assistance with this work. This work was supported by the National Natural Science Foundation of China (Grant Nos. 12674355 and 12304290), Beijing National Laboratory for Condensed Matter Physics (Grant No. 2025BNLCMPKF017), and the Fundamental Research Funds for the Central Universities (010-63263115). 
 
\textit{Data availability.}---Supporting data and code are available from the author upon reasonable request.

\bibliography{references}
\clearpage
\onecolumngrid
\setcounter{page}{1}\renewcommand{\thepage}{S\arabic{page}}
\setcounter{equation}{0}\renewcommand{\theequation}{S\arabic{equation}}
\setcounter{figure}{0}\renewcommand{\thefigure}{S\arabic{figure}}
\setcounter{table}{0}\renewcommand{\thetable}{S\arabic{table}}
\begin{center}
\textbf{\large Supplemental Material}\par\medskip
\textbf{Strong Mpemba effect in quantum scrambling}\par\smallskip
Lei Pan
\end{center}
\section{Accessible channels and asymptotic rate selection}
The closed equations for Brownian spins and the fresh circuit both contain a positive quadratic forcing term, allowing their asymptotic decay rates to be determined from a common argument once convergence to the stationary point is established.

Let $A(t),B(t)>0$ solve $A'=-\alpha A+uB^2$, $B'=-\mu B+vAB$, with $\alpha,\mu,u>0$ and finite real $v$, and suppose the solution exists globally and converges to $(0,0)$. Eventually $|vA|<\mu/2$, so $B$ decays exponentially. Variation of constants in the $A$ equation gives an exponential bound on $A$ and makes $\int_0^\infty A$ finite. The exact expressions
\[
 B(t)=B(0)e^{-\mu t+v\int_0^t A},\qquad
 A(t)=e^{-\alpha t}\left[A(0)+u\int_0^t e^{\alpha s}B(s)^2\dd s\right]
\]
then imply $B\sim C_Be^{-\mu t}$ with $C_B>0$, and
\[
 A(t)\sim\begin{cases}
 C_Ae^{-\alpha t},&\alpha<2\mu,\\
 uC_B^2t e^{-2\mu t},&\alpha=2\mu,\\
 uC_B^2(\alpha-2\mu)^{-1}e^{-2\mu t},&\alpha>2\mu.
 \end{cases}
\]
The first coefficient is positive because the initial value and forcing are positive. Hence $\lambda_A=\min(\alpha,2\mu)$ and $\lambda_B=\mu$. If $A(0)>B(0)$, the strict rate-separated reversal occurs when $\alpha>\mu$. The conclusion uses both the parity-compatible closure and convergence to the stationary point.

For the normalized subclass $u=\alpha$ and $v=\mu$, the initial values $A(0)=1$ and $B(0)=x\in(0,1)$ converge to the origin for every $\alpha,\mu>0$. The rectangle $0\le A\le1$, $0\le B\le x$ is invariant and $B$ decreases. A positive limiting value of $B$ would give $A\to B^2<1$ through the first equation and hence a strictly negative limiting logarithmic derivative of $B$, establishing that $B\to0$ and then $A\to0$. The rate criterion therefore holds throughout this two-parameter family, and the strict condition $\alpha>\mu$ defines its sQME region.

For a positive sequence converging to zero under $A_{n+1}=aA_n+bB_n^2$, $B_{n+1}=B_n(c+dA_n)$, assume $0<a,c<1$, $b>0$, and $c+dA_n>0$. Eventually $B_n$ is exponentially bounded, and the forced recurrence makes $A_n$ summable. Thus
\[
 B_n\sim C_Bc^n,\quad
 A_n=a^nA_0+b\sum_{j<n}a^{n-1-j}B_j^2,
\]
with $C_B>0$. The asymptotic form is $A_n\sim C_Aa^n$ for $a>c^2$, becomes $A_n\sim(bC_B^2/a)na^n$ at $a=c^2$, and is $A_n\sim[bC_B^2/(c^2-a)]c^{2n}$ for $a<c^2$. The asymptotic decay rates are $\lambda_A=\min(-\log a,-2\log c)$ and $\lambda_B=-\log c$. Strict acceleration requires $a<c$.

The invariance of these equations under $B\mapsto-B$, $A\mapsto A$ allows the even-parity channel to be fed by pairs of odd-parity contributions. Within the class of perturbed solutions that remain positive and converge to zero, a fixed positive leakage $\epsilon B$ in the continuous $A$ equation, or $\epsilon B_n$ in the discrete update, restores a contribution with the slower $B$ rate whenever $\alpha>\mu$ or $a<c$. The asymptotic rates then coincide, while a strict finite-time reversal persists for sufficiently small leakage. This separates the stability of a finite-time crossing from that of the asymptotic rate selection. The SYK equations give a related constraint through $B^2\le A\le x^{-2}B^2$, which bounds the ratio of the two correlators quadratically. The resonant scalar closure $\alpha=2\mu$ instead has $A/B^2\sim t$. Both structures determine the late dynamics through the channels accessed by the chosen probes.

\section{OTOC trajectories, coherent oscillations, and finite contrast}
All figures show the raw OTOC values with their original initial contrast, and the common plateau vanishes in the thermodynamic limit. The finite-size Brownian and circuit distance comparisons subtract the stationary plateaus specified below. The Brownian limiting equations and fresh-circuit map give positive, monotone curves with real decay factors. In the quenched static and fixed Floquet examples the leading Green-function poles form complex conjugate pairs. These poles generate smooth oscillatory prefactors in the raw OTOCs, including small coherent revivals of the faster curve that persist under time-step refinement. For static SYK the first resolved revival is near $t=4.06$, at $F_A\simeq7.45\times10^{-10}$, with an approximately $11.1\%$ relative rise. For the main Floquet drive it is near $t=5.31$, at $F_A\simeq4.45\times10^{-11}$, with an approximately $10.5\%$ rise. Halving $h$ from $0.0125$ to $0.00625$ reproduces these amplitudes and windows. Such tiny-signal revivals coexist with the asymptotic decay rates and the quadratic bound. Separate time windows display the finite-contrast crossing and the subsequent decay, with calculated trajectories extending to $t=30$ and values of roughly $10^{-55}$. Continuous curves display the directly computed data, while dotted guides indicate the independently derived asymptotic decay rates.

The fixed-$x$ OTOC probes a generating function for the transfer of operator weight away from small sizes, and an extensive parity mask makes its finite-time crossing observable. Growth of a local seed to size $O(M)$ takes a time of order $\log M$ in the exponential regime. The asymptotic rate theorem concerns the generating function after the large-$M$ limit has been taken at fixed time.
\subsection*{Finite-size convergence of the crossing and reversed contrast}

\begin{figure}[t]
\centering
\includegraphics[width=0.52\textwidth]{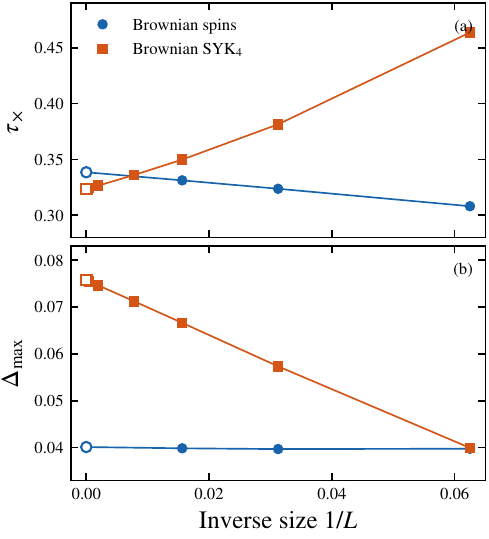}
\caption{Finite-size visibility of the sQME in raw OTOCs. Brownian spins use $\beta=1$, $r=1/8$, and $L=N=16,32,64$. Brownian SYK$_4$ uses $r=1/4$ and $L=M=16,32,64,128,512,2048$. Panel (a) shows the first crossing time and panel (b) shows the maximum reversed contrast within $0\le\tau\le1.5$. Open symbols at $1/L=0$ are calculated from the limiting equations, giving $(\tau_\times,\Delta_{\max})\simeq(0.33847,0.04013)$ for spins and $(0.32349,0.07571)$ for SYK$_4$. Lines connect data points to guide the eye.}
\label{fig:finite-size-visibility}
\end{figure}

The finite-time observability of the reversal can be followed directly in the raw OTOCs. We define $\tau_\times$ as their first crossing and $\Delta_{\max}=\max_{0\le\tau\le1.5}[F_B(\tau)-F_A(\tau)]$, using $\tau=\kappa t$ for Brownian spins and $\tau=\mathcal Jt$ for Brownian SYK$_4$, as in the Letter. Figure~\ref{fig:finite-size-visibility} compares the exact population dynamics at increasing size with the limiting equations. The initial separations remain $1/4$ and $1/2$ in the two models, respectively, while the crossing times approach finite values and the reversed contrasts approach strictly positive limits. The numerical propagation conserves total probability to $6\times10^{-14}$, and reducing the interpolation grid from $0.01$ to $0.005$ changes the crossing time by less than $6\times10^{-9}$ and the maximum contrast by less than $5\times10^{-10}$.

This convergence also follows from the structure of the population generators. Their action on the two normalized readouts has a bound independent of size, so the finite-size correlators are equicontinuous on every compact time interval. Together with their fixed-time limits, this gives uniform convergence on such intervals. The limiting crossing is simple in each model, which implies convergence of its location, while uniform convergence directly gives convergence of the maximum contrast on the fixed interval. These properties establish a finite crossing time and nonzero reversed contrast in the thermodynamic limit. The stationary value of $F_A$ is $-2/(2^{2N-1}-2)$ for the spin model and $-2/(2^{M-1}-2)$ for Brownian SYK$_4$, whereas $F_B$ has zero stationary value. On the displayed positive branches, subtracting these plateaus changes the reversed distance contrast by exactly the stationary value of $F_A$. The largest such correction in the figure is $6.2\times10^{-5}$, at $M=16$, and it vanishes exponentially with size.

The matching circuit gives a complementary discrete-time check. At $r=1/8$, the exact finite-size first-layer contrast is $F_{B,1}-F_{A,1}=(N+6)/[24(N-1)]$, which is positive and approaches $1/24$. The first crossing therefore remains at one layer for every admissible size. For $N=16,32,64$, the maximum contrasts over the first eight layers are approximately $0.06111$, $0.05108$, and $0.04630$. The limiting map gives a maximum contrast of approximately $0.04567$ at layer five, preserving a finite observable reversal as the system grows.

\section{All-to-all Brownian spins with local probes and a complete parameter boundary}

Let $N$ spin-$1/2$ sites carry Pauli operators $X_i,Y_i,Z_i$. The Hamiltonian is
\begin{equation}
 H(t)=\sum_{i<j}\left[\sum_{a,b\in\{x,y\}}J^{ab}_{ij}(t)\sigma_i^a\sigma_j^b
 +J^{zz}_{ij}(t)Z_iZ_j\right].
\end{equation}
All coefficients are independent real Gaussian white noises with covariance
\[
 \mathbb E J^{ab}_{ij}(t)J^{cd}_{kl}(t')=
 \frac{\kappa\delta_{ik}\delta_{jl}\delta_{ac}\delta_{bd}}{4(N-1)}\delta(t-t'),
 \qquad
 \mathbb E J^{zz}_{ij}(t)J^{zz}_{kl}(t')=
 \frac{\beta\kappa\delta_{ik}\delta_{jl}}{4(N-1)}\delta(t-t'),\quad\beta\ge0.
\]
In dimensionless time $\tau=\kappa t$, every realization conserves the total parity $\Pi=\prod_iZ_i$, while the transverse terms create and annihilate pairs and thereby change magnetization within a fixed parity sector. We evaluate both measurements in the same stationary state $\rho=I/2^N$ and, for $K/N\to r$, choose the common operator and probes
\[
 W=\prod_{j=1}^{K}Z_j,\qquad V_{A,i}=Z_i,\qquad V_{B,i}=X_i,
\]
with the corresponding OTOCs
\begin{equation}
 F_A(\tau)=\frac{1}{N2^N}\sum_i\mathbb E\operatorname{Tr}[W(\tau)Z_iW(\tau)Z_i],\qquad
 F_B(\tau)=\frac{1}{N2^N}\sum_i\mathbb E\operatorname{Tr}[W(\tau)X_iW(\tau)X_i].
\end{equation}
The two probes are Pauli operators of the same degree acting on single sites, whereas the common $W$ has extensive support. At time zero $(F_A,F_B)=(1,1-2r)$. The figures use $r=1/8$, giving a finite initial separation $1/4$. The analytical result holds for every fixed $0<r<1/2$.

\subsection{Exact finite-size generator}
For a Pauli string let $z$ count $Z$ factors, $m$ count $X$ or $Y$ factors, and $i=N-z-m$ count identities. The squared Pauli-string coefficients, averaged over the noise, obey an exact classical count process whose transitions are
\[
\begin{array}{c|c}
(z,m)\to(z-1,m+2)&4zi/(N-1)\\
(z,m)\to(z+1,m-2)&m(m-1)/(N-1)\\
(z,m)\to(z+1,m)&(2+\beta)im/(N-1)\\
(z,m)\to(z-1,m)&(2+\beta)zm/(N-1).
\end{array}
\]
The diagonal is minus the sum of outgoing rates. The initial vector is the point mass at $(z,m)=(K,0)$, and the readouts are
\[
 F_A=\left\langle1-\frac{2m}{N}\right\rangle,
 \qquad F_B=\left\langle1-\frac{2z+m}{N}\right\rangle,
 \qquad \ell_W=\left\langle\frac{z+m}{N}\right\rangle.
\]
Transverse parity $m\bmod2$ is conserved. In the active even sector, the identity and total-parity states are excluded. The exact stationary values are
\[
 F_{A,\infty}=-\frac{2}{2^{2N-1}-2},\qquad F_{B,\infty}=0.
\]
Finite-size late distances subtract these plateaus. In the thermodynamic limit both curves are positive and approach zero, so their distances equal the raw OTOCs.

\subsection{Equations in the thermodynamic limit and classification at all densities}
At fixed $\tau$, the count densities concentrate as $N\to\infty$. Set $c=2+\beta$, $u=F_A$, and $v=F_B$. Their closed equations are
\begin{equation}
 \dot u=-4(u-v^2),\qquad \dot v=-c(1-u)v,
 \qquad (u_0,v_0)=(1,1-2r).
 \label{eq:spin_general}
\end{equation}
For $0<r<1/2$, the region $0<v<1$, $v^2\le u\le1$ is invariant. Both $u$ and $v$ decrease, and the only reachable limiting fixed point is $(0,0)$. The common operator grows to $\ell_W=(3-u-2v)/4\to3/4$.

The integral solutions are
\begin{equation}
 v(\tau)=v_0e^{-c\tau}\exp\left[c\int_0^\tau u(s)\,ds\right],\qquad
 u(\tau)=e^{-4\tau}\left[1+4\int_0^\tau e^{4s}v(s)^2\,ds\right].
\end{equation}
Convergence to zero supplies an initial exponential estimate that makes $u$ integrable and therefore gives $v\sim C_Be^{-c\tau}$ with $C_B>0$. For $c>2$ the second integral converges, so $u\sim C_Ae^{-4\tau}$ with $C_A>0$. At $c=2$, $u\sim4C_B^2\tau e^{-4\tau}$. The asymptotic decay rates exist in both cases.

At any crossing $u=v=s\in(0,1)$,
\begin{equation}
 \frac{d}{d\tau}(u-v)=(c-4)s(1-s).
\end{equation}
The resulting classification covers the entire physical parameter range for every fixed $0<r<1/2$, as summarized by
\[
\begin{array}{c|c|c}
\beta& (\lambda_A,\lambda_B)&\text{Ordering reversal}\\\hline
0&(4,2)\ \text{with }\tau e^{-4\tau}\text{ in }A&\text{unique, finite}\rule{0pt}{13pt}\\
0<\beta<2&(4,2+\beta)&\text{unique, finite}\\
\beta=2&(4,4)&\text{none}\\
\beta>2&(4,2+\beta)&\text{none, }A\text{ is asymptotically slower}.
\end{array}
\]
For $\beta=2$, the exact difference equation is $(u-v)'=-4(1+v)(u-v)$, preserving its positive initial sign. For $\beta>2$, the positive initial difference and the crossing derivative preserve the original ordering. Parity preserves the sector selection throughout this parameter range, while the anisotropy determines the ordering of the accessible rates. The boundary $\beta=2$ is independent of the mask density. For $r>1/2$, the sign of $F_B$ is negative, and the distance comparison reduces to the same equations for $v=|F_B|$ with $r$ replaced by $1-r$. At $r=1/2$, $F_B$ is identically zero. At $r=0,1$, $W$ equals the identity or the conserved total parity. The comparison of two positive relaxing distances therefore uses the open density intervals on either side of $r=1/2$.

At the main choice $\beta=1$, $r=1/8$,
\[
 \tau_\times=0.3384741867,\qquad F_\times=0.6000155247,\qquad
 \lambda_A=4,\quad\lambda_B=3.
\]
Changing $r$ to $1/16,1/4,3/8$ gives crossing times approximately $0.2949770,0.4831242,0.8580789$, respectively. Equation~\eqref{eq:spin_general} establishes the crossing throughout the stated density interval and gives these numerical values at representative densities.

\subsection{Both local probes scramble}
At dilute operator density, the branching processes are $Z\to TT$ at rate $4$ and $T\to ZT$ at rate $c$. Consequently
\[
 \frac{d}{d\tau}\binom{\langle n_Z\rangle}{\langle n_T\rangle}
 =\begin{pmatrix}-4&c\\8&0\end{pmatrix}\binom{\langle n_Z\rangle}{\langle n_T\rangle},
 \qquad \lambda_{\rm grow}=-2+\sqrt{4+8c}>0.
\]
Both a $Z_i$ seed and an $X_i$ seed overlap the Perron growing mode, and at $\beta=1$ their common early growth exponent is $\sqrt{28}-2\simeq3.291503$, while their asymptotic OTOC decay rates are $4$ and $3$. Here both probes have the same Pauli degree. Their distinct sector rates complement the one-root/two-root factorization underlying the SYK rate ratio.

\section{Finite gates and exact discrete relaxation in a fresh random circuit}
At each layer draw a uniform perfect matching of all $N$ sites. On every matched pair, draw an independent $U_{ij}=U_+\oplus U_-$, with independent Haar $U(2)$ blocks in the $Z_iZ_j=+1$ and $-1$ subspaces. Every layer preserves $\Pi=\prod_iZ_i$, and all gates and matchings are redrawn on the next layer. The state, $W$, $V_A$, and $V_B$ are exactly those of the spin model above. This ensemble describes finite random gates with independent sampling at every layer.

The exact local second-moment rule leaves $II$ and $ZZ$ unchanged, mixes the six remaining parity-even Paulis $ZI,IZ,XX,XY,YX,YY$ uniformly with weight $1/6$, and mixes the eight odd Paulis uniformly with weight $1/8$. In the three-type notation $I,Z,T$, the resulting pair rules are
\[
\begin{array}{c|l}
II&II\text{ with probability }1\\
ZZ&ZZ\text{ with probability }1\\
IZ,ZI,TT&IZ/ZI\text{ combined with probability }1/3,\ TT\text{ with }2/3\\
IT,TI,ZT,TZ&IT/TI\text{ combined with probability }1/2,\ ZT/TZ\text{ with }1/2.
\end{array}
\]
Summing this local kernel over all perfect matchings gives the exact finite-$N$ count matrix. At fixed layer number followed by $N\to\infty$, independent partner sampling gives
\begin{equation}
 u_{n+1}=\frac{u_n+2v_n^2}{3},\qquad
 v_{n+1}=\frac{1+u_n}{2}v_n,
 \qquad(u_0,v_0)=(1,1-2r).
 \label{eq:circuit_general}
\end{equation}
For every fixed $0<r<1/2$, the same invariant region is preserved, both sequences decrease, and their limit is zero. Their exact iterated forms are
\[
 v_n=v_0 2^{-n}\prod_{k=0}^{n-1}(1+u_k),\qquad
 u_n=3^{-n}\left[1+2\sum_{k=0}^{n-1}3^k v_k^2\right].
\]
The product and series converge to finite positive constants, because the forcing $v_k^2$ decays faster than $3^{-k}$. Hence
\begin{equation}
 u_n\sim C_A3^{-n},\qquad v_n\sim C_B2^{-n},\qquad
 (\lambda_A,\lambda_B)=(\log3,\log2).
\end{equation}
These asymptotic decay rates are measured per complete matching layer. A finite crossing follows from the positive initial difference and $u_n/v_n\to0$. Once $u_n\le v_n$, the next difference is negative throughout $v_n^2\le u_n\le v_n$, so the reversed ordering persists.

The first-layer difference $(2v_0-1)(v_0-1)/3$ gives a strict first-layer reversal for $0<r<1/4$. At $r=1/4$ the curves coincide at layer one and reverse at layer two, whereas $1/4<r<1/2$ gives a later crossing. At $r=1/8$, $(u_1,v_1)=(17/24,3/4)$. At finite size the exact values are
\[
 F_A(1)=1-\frac{8K(N-K)}{3N(N-1)},\qquad F_B(1)=1-\frac{2K}{N}.
\]
In particular, $K=N/8$ gives $F_A(1)=(17N-24)/[24(N-1)]<3/4$ at every allowed finite size.

The growth of both local probes follows from the dilute mean-size offspring matrix
\[
 \binom{\langle n_Z\rangle}{\langle n_T\rangle}_{n+1}
 =\begin{pmatrix}1/3&1/2\\4/3&1\end{pmatrix}
 \binom{\langle n_Z\rangle}{\langle n_T\rangle}_n,
 \quad \mu_{\rm grow}=\frac{2+\sqrt7}{3}>1.
\]
Both seeds overlap its positive growing eigenvector. In particular an $X_i$ seed grows from mean size $1$ to $3/2$ in the first layer, although the chosen OTOC has $F_B(1)=F_B(0)$. Thus operator growth already occurs during the first layer even though this particular OTOC initially stays constant.

\section{Finite-size dynamics and microscopic verification}
The finite-size calculation evolves the exact sparse count generator for Brownian spins and the exact matching recursion for the circuit. These deterministic ensemble equations give the following rates and crossing data.
\begin{center}
\begin{tabular}{r|rrr|rrr}
&\multicolumn{3}{c|}{Brownian, $\beta=1$}&\multicolumn{3}{c}{Fresh circuit}\\
$N$&$\lambda_A$&$\lambda_B$&$\tau_\times$&$\lambda_A$&$\lambda_B$&$F_A(1)$\\\hline
16&3.61352435&2.82170762&0.308063205&0.73614784&0.59125251&0.688888889\\
32&3.85631782&2.92208056&0.323695000&0.91283164&0.64493817&0.698924731\\
64&3.93325993&2.96308192&0.331210959&0.99537288&0.66941822&0.703703704\\
$\infty$&4&3&0.338474187&$\log3$&$\log2$&$17/24$
\end{tabular}
\end{center}
The finite-size spectral calculations resolve reflection under $z\leftrightarrow N-z-m$, for which the $A$ readout is even and the $B$ readout is odd. At $N=16,32$, the leading source--readout coefficients are $(a_A,a_B)=(18.8225747,4.3311445)$ and $(152.7785168,3.8269196)$ for Brownian evolution, and $(22.3638202,8.4991749)$ and $(357.8439241,9.9661585)$ for the circuit. These floating-point coefficients resolve nonzero overlaps at the stated sizes. Individual amplitudes at larger sizes become ill-conditioned through rare-state weights and near-degenerate eigenvalues. The spectral calculation establishes the finite-size rate comparison at the three listed sizes, and the closed limiting equations determine the ordering in the thermodynamic limit.

Probability normalization errors are below $2.7\times10^{-14}$. An independent full-Pauli-basis calculation at $N=4$ reproduces the Brownian lumping to $1.78\times10^{-15}$ and the circuit lumping to $4.44\times10^{-16}$. The full $256\times256$ circuit matrix has rank $40$ and $216$ zero eigenvalues. This singular one-layer map exhibits a finite-gate structure distinct from the invertible exponential generated by a bounded finite-dimensional Brownian operator.

Both local seeds were also evolved in their appropriate even/odd count sectors at $N=64$. The normalized sizes of $(Z_i,X_i,W)$ reach $(0.749577,0.749087,0.749987)$ at $\tau=4$ and $(0.749955,0.749855,0.749999)$ at circuit layer $24$. Both probes therefore approach the scrambled mean Pauli weight $3N/4$, consistently with the independent microscopic checks.
\section{Brownian SYK$_4$ with local fermionic probes}

\subsection{Hamiltonian and OTOC protocol}
Let $M=2N$ and $\{\gamma_a,\gamma_b\}=2\delta_{ab}$. For an ordered subset $I$, set $\Gamma_I=(-i)^{|I|(|I|-1)/2}\prod_{a\in I}\gamma_a$. The Hamiltonian is
\[
 H(t)=\sum_{|I|=4}J_I(t)\Gamma_I,\qquad
 \mathbb E[J_I(t)J_{I'}(t')]=\frac{\mathcal J}{2\mathcal C_M}\delta_{II'}\delta(t-t'),\qquad \tau=\mathcal J t.
\]
The independent Gaussian increments generate unitary evolution with the corresponding It\^o drift. Here $\mathcal C_M=\binom{M-1}{3}$, and the coupling normalization and time coordinate are the same as in the Letter.

At infinite temperature, define
\[
 \rho=I/2^N,\qquad Z_j=-i\gamma_{2j}\gamma_{2j+1}=1-2n_j,\qquad
 W=\prod_{j=0}^{K-1}Z_j,\qquad r=K/N,\quad x=1-2r,
\]
with fixed $0<r<1/2$. The two comparison families are the local fermionic operators
\[
 V_{A,j}=Z_j,\qquad V_{B,a}=\gamma_a,
\]
and the OTOCs are
\[
 F_{A,M}(\tau)=\frac1N\sum_{j=0}^{N-1}\mathbb E\operatorname{Tr}[\rho W(\tau)Z_jW(\tau)Z_j],\qquad
 F_{B,M}(\tau)=\frac1M\sum_{a=0}^{M-1}\mathbb E\operatorname{Tr}[\rho W(\tau)\gamma_aW(\tau)\gamma_a].
\]
The two correlators share the same $W$, Hamiltonian, and stationary state, and initially $F_{A,M}=1$ and $F_{B,M}=1-2K/N=x$. Thus $x=1/2$, or $K=N/4$, gives an initial difference $1/2$ at every allowed size. Both probes are individual local fermionic operators, and the common $W$ has extensive support. A Jordan--Wigner transformation represents a local Majorana by a spin string.

\subsection{Exact solution in the thermodynamic limit and a finite-contrast sQME}
The probability of a Majorana string changes under an anticommuting quartic increment at rate $2/\mathcal C_M$ per unit $\tau$. A dilute root branches $1\to3$ at rate $2$, its mean size grows as $e^{4\tau}$, and its return amplitude is $G(\tau)=e^{-\tau}$. The size-generating function $F_B=f_x$ therefore solves $f_x'=2(f_x^3-f_x)$, $f_x(0)=x$. The two roots of a local $Z_j$ have the same initial mask sign, giving
\[
 F_B(\tau)=\frac{x e^{-2\tau}}{\sqrt{1-x^2+x^2e^{-4\tau}}},\qquad
 F_A(\tau)=F_B(\tau)^2+(1-x^2)e^{-4\tau}.
\]
Equivalently the two physical OTOCs satisfy the closed system
\[
 F_B'=-2F_B(1-F_B^2),\qquad F_A'=-4(F_A-F_B^4),\qquad(F_A(0),F_B(0))=(1,x).
\]
Both correlators decrease toward the shared zero plateau. The exact quadratic bounds are
\[
 F_B^2\le F_A\le x^{-2}F_B^2.
\]
For every fixed $0<x<1$, the positive asymptotic amplitudes are
\[
 F_B(\tau)\sim\frac{x}{\sqrt{1-x^2}}e^{-2\tau},\qquad
 F_A(\tau)\sim\left[\frac{x^2}{1-x^2}+1-x^2\right]e^{-4\tau}.
\]
Thus $\lambda_A=4$ and $\lambda_B=2$, measured per unit $\tau$. All primes in this subsection denote derivatives with respect to $\tau$. On a crossing $F_A=F_B=u\in(0,1)$,
\[
 (F_A-F_B)'=-2u(1-u)(2u^2+u+1)<0.
\]
Since the initial difference is positive and the late ratio vanishes, there is exactly one downward crossing. At $x=1/2$ it occurs at
\[
 \tau_\times=0.3234864687,\qquad F_\times=0.2893819913.
\]
The crossing signal is the root in $(0,1/2)$ of $4F_\times^3-4F_\times^2-13F_\times+4=0$. The initial separation and crossing signal both remain finite as $M\to\infty$. The quoted values refer to the raw correlators.

The two probes spread with mean sizes that, in the leading large-$M$ dilute-growth regime, obey
\[
 m_B(\tau)=e^{4\tau},\qquad m_A(\tau)=2e^{4\tau}.
\]
They share the early growth exponent $4$ while exhibiting different asymptotic OTOC decay rates, and their finite-$M$ growth follows these expressions before saturation. The common extensive $W$ also spreads as its size density $(1-F_B)/2$ increases from $r$ to $1/2$.

\subsection{Finite-size master equation and convergence}
To retain the paired readout, mark the two Majoranas of one physical $Z_j$. A state $(a,k)$ has $a=0,1,2$ occupied marked labels and $k$ occupied labels among the other $M-2$. Define its population generator by $\partial_\tau P=\mathsf Q_M P$. With $b$ marked labels in the quartic term, of which $u$ are occupied, and $v$ occupied unmarked labels, the transition is
\[
 (a,k)\longrightarrow(a+b-2u,k+4-b-2v),\quad
 (\mathsf Q_M)_{\mathrm{new},\mathrm{old}}\mathrel{+}=
 \frac{2\binom au\binom{2-a}{b-u}\binom kv\binom{M-2-k}{4-b-v}}{\mathcal C_M},
 \qquad u+v\text{ odd}.
\]
Invalid binomial coefficients vanish, and each diagonal entry is the negative sum of the outgoing rates. The initial total degree is $k_0=2K=rM$, and site averaging gives $P_{0,k_0}(0)=1-r$, $P_{2,k_0-2}(0)=r$. Exact readouts are
\[
 F_{A,M}=\sum_{a,k}(-1)^aP_{a,k},\qquad
 F_{B,M}=\sum_{a,k}\left[1-\frac{2(a+k)}M\right]P_{a,k}.
\]
Both readouts follow from the same evolution of $W$. The active even sector excludes the identity and total parity, giving the plateaus $F_{A,M,\infty}=-2/(2^{M-1}-2)$ and $F_{B,M,\infty}=0$. The finite-size distance comparison uses the deviation from this $A$ plateau.

The deterministic master equation gives the following distance-crossing results at $x=1/2$, expressed in the same time $\tau$ as the Letter.
\begin{center}
\begin{tabular}{rcc}\hline
$M$ & $\tau_\times$ & $D_\times$\\\hline
16&0.46381650&0.206341\\
32&0.38140306&0.252478\\
64&0.34979343&0.272125\\
128&0.33604552&0.281040\\
512&0.32652194&0.287348\\
2048&0.32423905&0.288877\\
$\infty$&0.32348647&0.289382\\\hline
\end{tabular}
\end{center}
The largest probability-normalization error is $1.3\times10^{-13}$. A full enumeration of all $M=8$ Majorana strings and quartic terms reproduces the marked reduction to $6.7\times10^{-16}$ in the $\tau$ convention. Resolving the exact complement-even/odd blocks gives accessible finite-$M$ asymptotic decay rates, per $\tau$, of $(2.789374,1.934066)$ at $M=16$, $(3.452314,1.990632)$ at $M=32$, and $(3.794342,1.998202)$ at $M=64$. Their leading readout-source products are nonzero in these directly resolved cases. These finite-size spectral statements apply to the three directly resolved values of $M$. An equivalent form of the selection rule follows directly from the finite-size symmetry. In the common-$W$ calculation, multiplication by total parity maps $(a,k)$ to $(2-a,M-2-k)$. The A readout is even under this reflection, while the B readout is odd. In the swapped local-probe picture, this is the exact one-replica fermion-parity selection of the doubled generator. This exact selection rule applies at finite size, and the spectral analysis identifies the next rate accessible to each readout.

\section{Conventions, physical observables, and order of limits}

We use $M=2N$ Hermitian Majoranas with $\gamma_a^2=1$, indexed from $0$ to $M-1$. For an ordered subset $S$ of cardinality $s$, define the Hermitian orthonormal string $\Gamma_S=(-\ii)^{s(s-1)/2}\prod_{a\in S}\gamma_a$, so that $2^{-N}\tr(\Gamma_S\Gamma_{S'})=\delta_{SS'}$. Each even-$q$ Hamiltonian is $H_\mu=\sum_{|I|=q}J_I^{(\mu)}\Gamma_I$ with independent centered Gaussian coefficients of variance $[4\binom{M-1}{q-1}]^{-1}$. The main text uses $q=4$. In this convention the leading infinite-temperature two-point function has $G(0)=1$ and $G''(0)=-1$. Frequencies, times, and asymptotic decay rates throughout the static and smooth-drive calculations refer to this normalization.

The common density matrix is exactly $I/2^N$. The complex fermion $c_j=(\gamma_{2j}+\ii\gamma_{2j+1})/2$ has $Z_j=1-2c_j^\dagger c_j=-\ii\gamma_{2j}\gamma_{2j+1}$. Let $\mathcal A$ be the first $k=2K$ Majoranas and $W=\prod_{j<K}Z_j$. The two probes are $V_{A,j}=Z_j$ and $V_{B,a}=\gamma_a$. The averages over $j$ or $a$ are part of the stated observable, and $\E$ additionally averages the quenched Gaussian couplings. The physical density matrix remains stationary throughout the comparison. The odd fermionic insertion enters an OTOC with even total parity. The insertion is local in the fermionic variables and becomes a spin string under a Jordan--Wigner transformation.

The initial trace is determined solely by commutation. Every $Z_j$ commutes with $W$, whereas $\gamma_a$ anticommutes with $W$ exactly when $a\in\mathcal A$. Hence
\[
 F_{A,M}(0)=1,\qquad F_{B,M}(0)=1-\frac{2k}{M}=1-\frac{2K}{N}.
\]
We keep $r=k/M=K/N\to(1-x)/2$ fixed, with $0<x<1$. The principal choice $x=1/2$ corresponds to $r=1/4$. The positive-weight argument applies to $0<x<1$, while a balanced $r=1/2$ mask gives $x=0$. The finite-contrast comparison studied here has initial difference $1-x$, independent of $M$. The asymptotic correlator is defined by $F_s(t)=\lim_{M\to\infty}F_{s,M}(t)$, with the limit $t\to\infty$ taken afterward. The extensive support of $W$ gives a finite initial separation and a bounded generating function in this limit. At fixed finite $M$, individual closed realizations have quasiperiodic evolution with recurrences, and disorder-averaged late dynamics require a separate finite-size analysis.

\section{From an ordinary OTOC to operator size}

Trace cyclicity transforms the OTOC into an overlap of the evolved local probe with a parity mask. For static $H$, the Gaussian ensemble is invariant under $H\mapsto-H$, so averaged forward and backward overlaps agree. Let $P_{s,M}^{(1)}(t)$ be the disorder- and initial-label-averaged size distribution of a single evolving Majorana. Orthogonal invariance makes the labels of a fixed-size string exchangeable, giving the exact finite-$M$ identity
\begin{equation}
 F_{B,M}(t)=\sum_{s\ \mathrm{odd}}P_{s,M}^{(1)}(t)Q_{M,k}(s),\qquad
 Q_{M,k}(s)=\frac{\sum_\ell(-1)^\ell\binom{k}{\ell}\binom{M-k}{s-\ell}}{\binom Ms}.
 \label{eq:hypergeom}
\end{equation}
The signed hypergeometric weight approaches $x^s$ at fixed $s$ and $k/M\to r$. At fixed time the leading large-$M$ expansion has finite size moments, so truncation at finite $s$ followed by boundedness of $Q$ gives $F_B=\sum_sP_s^{(1)}x^s$. The resulting positive generating function obeys $0\le F_B\le x$ and weights the small-size part of the operator distribution. The same large-$M$ limit underlies the standard rooted-growth expansion of Ref.~\cite{Roberts2018}.

The fixed drive combines noncommuting Hamiltonians at different times. Its ensemble stationarity follows exactly because simultaneous time translation rotates $(H_1,H_2)$ by an orthogonal matrix, which preserves its Gaussian law. The covariance is
\begin{equation}
 C_a(t-s)=\bm v(t)\cdot\bm v(s),\qquad
 \bm v(t)=(\sqrt{1-a^2},a\cos\Omega t,a\sin\Omega t),\quad \norm{\bm v(t)}=1.
 \label{eq:covariance}
\end{equation}
Each realization uses the same frozen couplings at every period and therefore repeats the same Floquet unitary. Gaussian interval reversal together with sign inversion, $H(s)\mapsto-H(t-s)$ on a fixed interval $[0,t]$, also preserves this ensemble because its covariance is real, even, and stationary. This identifies the averaged equal-time forward and backward probe overlaps.

For the two-time kernel we use the Heisenberg probe $O_H(t)=U(t,0)^\dagger\gamma_a U(t,0)$. Its identity-weight overlap is stationary after averaging. Cyclicity of the physical OTOC instead produces $O_S(t)=U(t,0)\gamma_a U(t,0)^\dagger$. The two probe evolutions generally have distinct unequal-time overlaps. Ensemble interval reversal identifies the equal-time weighted overlaps entering the physical OTOC, while the two-time dynamical equation uses the stationary Heisenberg kernel.

\section{Large-$M$ dynamical equations and paired-root identity}

Expand $O_H(t)=\sum_Sc_S(t)\Gamma_S$. For $0<x<1$, the two-time kernel is the weighted Gram kernel $f_x(t_1,t_2)=\sum_Sx^{|S|}\E[c_S(t_1)c_S(t_2)]$. Organizing the dressed-fan expansion by the first branching times in the ket and bra gives an unsplit-root contribution $xG(t_1)G(t_2)$. A first split at $(u,v)$ combines two incoming dressed propagators with the covariance $C_a(u-v)$ and $q-1$ independent daughter overlaps. Summing the fans gives
\begin{align}
 G'(t)&=-\int_0^tG(t-u)C_a(u)G(u)^{q-1}\dd u,\label{eq:sd-sm}\\
 f_x(t_1,t_2)&=xG(t_1)G(t_2)\nonumber\\
 &\quad+\int_0^{t_1}\!\dd u\int_0^{t_2}\!\dd v\,
 G(t_1-u)G(t_2-v)C_a(u-v)f_x(u,v)^{q-1}.\label{eq:kb-sm}
\end{align}
The normalization of the vertex is one because $G''(0)=-1$. The bare covariance enters each vertex once and incorporates the temporal correlations of the static or periodic Hamiltonian. Conditioning on the initial root's mask sign $s=\pm1$ distinguishes its unsplit return, which records the fixed initial label, from the daughter labels, which sample the mask with mean $x$. This gives
\begin{equation}
 f_s(t_1,t_2)=f_x(t_1,t_2)+(s-x)G(t_1)G(t_2).
 \label{eq:conditional}
\end{equation}
A local $Z_j$ has two distinct roots whose joint interactions have total variance $O(M^{-1})$. Shared descendant labels are also suppressed at fixed time, so the two dressed forests factorize to leading order. Their initial positions remain correlated through the pairing geometry, with both roots lying in $\mathcal A$ for a fraction $r$ of the sites and outside for the remaining fraction $1-r$. Averaging their conditional products gives
\begin{align}
 F_A(t)&=r[f_x(t,t)-(1+x)G(t)^2]^2
 +(1-r)[f_x(t,t)+(1-x)G(t)^2]^2\nonumber\\
 &=F_B(t)^2+(1-x^2)G(t)^4.\label{eq:pair}
\end{align}
The cancellation of the term linear in $F_B G^2$ uses $r=(1-x)/2$. The identity holds throughout this continuous range of $r$. Several independent checks constrain the closure. At $x=1$, $f_1(t_1,t_2)=G(t_1-t_2)$ solves Eq.~\eqref{eq:kb-sm}, with the even extension of $G$. For static $q=2$, $G(t)=J_1(2t)/t$ and $f_x=xG(t_1-t_2)$, so $F_B=x$ remains constant. This free limit provides a stationary control for the interacting mixing dynamics. For static $q=4$, $x=1/2$, the short-time series are
\[
G(t)=1-\frac{t^2}{2}+\frac{t^4}{6}+O(t^6),\quad
F_B(t)=\frac12-\frac{3t^2}{8}+\frac{19t^4}{128}+O(t^6),\quad
F_A(t)=1-\frac{15t^2}{8}+\frac{245t^4}{128}+O(t^6).
\]
Their quadratic coefficients also follow directly from the finite-$M$ double commutator and subsequent large-$M$ counting.

\section{Positivity, mixing, and the late-time theorem}

The interacting rate theorem below uses even $q\ge4$, with $q=4$ in the Letter. Both $C_a$ and $f_x$ are positive-semidefinite kernels. The Schur product theorem makes $C_a\odot f_x^{\odot(q-1)}$ positive semidefinite, even when $C_a$ has negative values at particular time differences. Taking its quadratic form in Eq.~\eqref{eq:kb-sm} gives $F_B\ge xG^2$. Combining this with Eq.~\eqref{eq:pair} proves
\begin{equation}
 F_B^2\le F_A\le x^{-2}F_B^2,\qquad
 0\le\log F_A-2\log F_B\le-2\log x.
 \label{eq:logbound}
\end{equation}
The same factor-of-two relation therefore holds separately for the lower and upper logarithmic rates. If $F_B\to0$, then $F_A<F_B$ whenever $F_B<x^2$. Continuity and the initial ordering prove a finite crossing.

One PSD iteration also bounds the first-generation amplitudes. Define
\[
 A_\mu(t)=\int_0^tG(t-u)v_\mu(u)G(u)^{q-1}\dd u.
\]
Then $F_B\ge xG^2+x^{q-1}\sum_\mu A_\mu^2$. Equation~\eqref{eq:sd-sm} gives $-G'=\bm v(0)\cdot\bm A$ with $\norm{\bm v(0)}=1$, and hence
\begin{equation}
 F_B\ge xG^2+x^{q-1}G'^2.\label{eq:lower-sm}
\end{equation}
The bound follows from positivity of the Gram kernel and remains valid through sign changes of $G$ and $C_a$. The corresponding Gram-vector triangle inequality gives $h\le\sqrt{x}|G|+|G|*h^{q-1}$, with $h=\sqrt{F_B}\le\sqrt{x}$. A sufficient mixing condition is
\begin{equation}
 G(t)\to0,\qquad x^{(q-2)/2}\norm{G}_1<1.\label{eq:mixing}
\end{equation}
Indeed $h\le\sqrt{x}|G|+x^{(q-2)/2}|G|*h$ has an integrable renewal resolvent. A strict weighted version with $\int e^{\alpha t}|G(t)|\dd t$ supplies $h=O(e^{-\alpha t})$ for some positive $\alpha$.

Verification of the renewal condition at one $x_0\in(0,1)$ supplies a bound throughout the interval. Writing $F_x(t)=\E_{P(t)}x^S$ gives $F_x\le F_{x_0}$ for $x\le x_0$, while for $x>x_0$ concavity with $p=\log(x)/\log(x_0)\in(0,1)$ and $Y=x_0^S$ gives $F_x=\E Y^p\le(\E Y)^p=F_{x_0}^p$. Therefore exponential decay at $x_0$ seeds a positive exponential bound for each fixed $0<x<1$. The nonlinear bootstrap below improves this estimate to the same asymptotic decay rate for every such $x$, with finite constants and onset times at each fixed interior point. These constants and times may diverge as $x$ approaches an endpoint. The inequality $x\norm G_1<1$ supplies the initial sufficient interval, and the generating-function argument extends the result to every fixed $0<x<1$.

Suppose now that $G$ and its derivative have an isolated simple leading conjugate-pair expansion
\begin{equation}
 G(t)=e^{-\nu t}[A\cos\omega t+B\sin\omega t]+O(e^{-(\nu+\delta)t}),
 \quad \nu,\delta>0,\quad \omega\ne0,\quad A^2+B^2>0.
 \label{eq:pole-exp}
\end{equation}
If $h=O(e^{-\beta t})$, its nonlinear inequality improves this to exponent $\min\{\nu,(q-1)\beta\}$, with a possible polynomial factor at equality. Choosing a slightly smaller intermediate exponent and iterating finitely many times gives $(q-1)\beta>\nu$, at which point the convolution integral is bounded and $h=O(e^{-\nu t})$. Thus $F_B\le C e^{-2\nu t}$.

For the lower bound, put $\bm z=(\cos\omega t,\sin\omega t)$. The leading part of Eq.~\eqref{eq:lower-sm} is $e^{-2\nu t}\bm z^TQ\bm z$, where
\[
 Q=x\binom AB(A\ B)+x^{q-1}
 \binom{-\nu A+\omega B}{-\nu B-\omega A}
 (-\nu A+\omega B\quad-\nu B-\omega A).
\]
The positive determinant $x^q\omega^2(A^2+B^2)^2>0$ therefore gives $F_B\ge c e^{-2\nu t}$ at sufficiently late times. For a leading real simple pole, the term $xG^2$ gives the lower bound directly. Combining these bounds with Eq.~\eqref{eq:logbound} proves $\lambda_B=2\nu$ and $\lambda_A=4\nu$. The following sections establish the scalar premises required by this rate theorem.

Define the sustained threshold time $\tau_s(\epsilon)=\inf\{t:F_s(u)\le\epsilon\text{ for all }u\ge t\}$. Equation~\eqref{eq:logbound} gives the threshold bounds in the main text for both monotone and oscillatory trajectories. Exponential upper and lower envelopes give $\tau_s(\epsilon)=\lambda_s^{-1}\log(1/\epsilon)+O(1)$, and hence $\tau_A/\tau_B\to1/2$. The same arguments apply to stroboscopic thresholds, with rates per period $\Lambda_s=T\lambda_s$.

\section{All-time a posteriori certification of the static scalar equation}

We now establish the scalar premises for the unique causal solution of Eq.~\eqref{eq:sd-sm} at $q=4$, $C=1$, within the leading dynamics in the thermodynamic limit. Arb interval arithmetic at 192 bits~\cite{Johansson2017} bounds the residual of a reference function selected from the numerical solution, providing the error estimate used below.

Let $g$ be the explicit piecewise-quintic Hermite function on $[0,30]$ determined by saved exact decimal values of $g,g',g''$ on a mesh of spacing $0.05$. Setting the final value and first two derivatives to zero and extending $g$ by zero for $t>30$ gives a globally $C^2$ reference with $g(0)=1$. Define $K=g^3$, residual $r=g'+K*g$, and the linear resolvent $R'+K*R=0$, $R(0)=1$. Here $*$ is causal convolution. The residual is supported on $[0,60]$.

Write $R_1\ge\norm{r}_{1,\alpha}$, $C_g\ge\norm{g}_{\infty,\alpha}$, $I_g\ge\norm{g}_{1,\alpha}$, and $C_{gg}\ge\norm{g*g}_{\infty,\alpha}$, where the subscripts denote norms weighted by $e^{\alpha t}$. For $R_1<1$, the convergent weighted-$L^1$ Neumann series constructs the resolvent as $R=g*(\delta+r)^{-1}=g*\sum_{n\ge0}(-r)^{*n}$. This proves the required norm finiteness independently of the exact nonlinear solution. The identities $R=g-R*r$ and $R*g=g*g-(R*g)*r$ imply
\[
 C_R=\frac{C_g}{1-R_1}\ge\norm R_{\infty,\alpha},\quad
 I_R=\frac{I_g}{1-R_1}\ge\norm R_{1,\alpha},\quad
 C_H=\frac{C_{gg}}{1-R_1}\ge\norm{R*g}_{\infty,\alpha}.
\]
With $e=G-g$ and $H=R*g$, subtraction gives the exact error equation
\begin{align*}
 e={}&-R*r-3H*(g^2e)-3H*(ge^2)-H*e^3\\
 &-3R*(g^2e*e)-3R*(ge^2*e)-R*(e^3*e).
\end{align*}
Retain the first linear-in-$e$ term under an integrable Gronwall weight. Set $I_2\ge\int g^2$, $I_-\ge\int|g|e^{-\alpha t}$. Up to the first time the weighted error reaches $E$, the error equation gives the bound
\begin{equation}
 \Phi(E)=e^{3C_HI_2}\left[C_RR_1+c_2E^2+c_3E^3+c_4E^4\right],\quad
 \begin{cases}
 c_2=3C_HI_-+3I_RI_2,\\
 c_3=C_H/(2\alpha)+3I_RI_-,\\
 c_4=I_R/(2\alpha).
 \end{cases}
 \label{eq:boot-cert}
\end{equation}
The verified strict inequality $\Phi(E)<E$ rules out such a first hitting time, proving a global error bound and continuation of the solution. Polynomial convolutions are evaluated in Arb and converted to Bernstein coefficients to bound each full continuous cell interval. Exact decimal nodes and all interval outputs are included in the reproducibility package.

For the static solution, $\alpha=1/2$ and $E=4\times10^{-7}$ satisfy all inequalities. Thus $|G(t)-g(t)|\le E e^{-t/2}$ for every $t\ge0$. The weighted renewal product at $x=1/2$, weight $\beta=0.2$, is enclosed above by $0.840462<1$, using
\[
 \int_0^\infty e^{\beta t}|G(t)|\dd t\le
 \int_0^{30}e^{\beta t}|g(t)|\dd t+\frac{E}{\alpha-\beta}.
\]
This establishes the mixing condition with a strict margin.

\section{Certified pole isolation and asymptotic decay rates}

Define the exact self-energy denominator $D(z)=z+\widehat{G^3}(z)$ and the reference denominator $D_K(z)=z+\widehat K(z)$, where $K=g^3$. The global bound above implies, uniformly on $\Re z\ge-\sigma$ with $\sigma<3\alpha$,
\begin{equation}
 |D(z)-D_K(z)|\le
 3E\int e^{(\sigma-\alpha)t}|g|^2\dd t+
 3E^2\int e^{(\sigma-2\alpha)t}|g|\dd t+
 \frac{E^3}{3\alpha-\sigma}.
 \label{eq:rouche-error}
\end{equation}
The pole calculation bounds this error and uses certified complex values of $D_K$ together with a derivative bound to enclose each complete contour segment. An argument-principle count is transferred to $D$ by Rouch\'e's theorem. Separate small disks identify one zero each, and therefore simplicity. Weighted absolute self-energy bounds exclude the noncompact high-frequency part of the half-plane.

The resulting static count is exactly two zeros in $\Re z\ge-1.4$, one in each radius-$2\times10^{-5}$ disk centered at
\[
 -1.260995609\pm0.770141264\ii.
\]
Consequently $1.260975609\le\nu\le1.261015609$ and
\[
 2.521951218\le\lambda_B\le2.522031218,\qquad \lambda_A=2\lambda_B.
\]
The global exponential control makes the self-energy analytic for $\Re z>-1.5$. Contour shifting of $1/D(z)$ across the isolated simple pair, with the usual large-frequency subtraction, gives Eq.~\eqref{eq:pole-exp} and derivative control with a strictly smaller remainder. The simple poles have nonzero residues, completing the derivation of the asymptotic decay rates. The interval certificates give rigorous enclosures, and the continuum extrapolations below provide complementary floating-point estimates.

\section{Fixed Floquet model, extension of the bounds, and robustness}

The three quenched Hamiltonians generate the covariance in Eq.~\eqref{eq:covariance}, which has rank at most three in time and infinite temporal memory. Their pairwise commutators are nonzero with probability one. For two independent quartic draws,
\[
 \E\norm{[H_1,H_2]}_{\rm HS}^2=
 \frac{\binom M4[\binom{M-4}{3}+(M-4)]}{\binom{M-1}{3}^2}\sim\frac M4,
\]
with the normalized Hilbert-Schmidt norm. These commutators give a genuinely time-ordered evolution involving distinct Hamiltonians. The $H_0$ component also breaks the half-period sign relation $H(t+T/2)=-H(t)$ present at $a=1$.

All positivity, mixing, and rate arguments above apply because $C_a$ remains a Gram kernel and $|C_a|\le1$. For the fixed drive we use a compact $C^2$ piecewise-quintic reference through $t=45$ on cells of width $h=0.05$. On each cell, a degree-14 Taylor polynomial approximates $C(t)=3/4+(1/4)\cos4t$, with explicit remainder $\epsilon_C\le(4h)^{15}/(4\,15!)$. Put $K_{\rm p}=C_{\rm p}g^3$ and $\delta K=(C-C_{\rm p})g^3$. The residual is now $r=g'+K_{\rm p}*g$. The exact error identity acquires an additional term $-R*(\delta K*G)$ whose weighted supremum is bounded by $(C_H+I_RE)\norm{\delta K}_{1,\alpha}$. The other nonlinear bounds retain their form because $|C|\le1$.

The 512-bit interval calculation bounds the residual norm below $3.172\times10^{-9}$ and the covariance-kernel defect below $7.2\times10^{-24}$. With $\alpha=0.45$, $E=5\times10^{-6}$, the right side of the modified first-hitting inequality is below $4.095523\times10^{-6}<E$. Therefore
\[
 |G_a(t)-g(t)|\le5\times10^{-6}e^{-0.45t}\quad(t\ge0),\qquad
 \frac12\int_0^\infty e^{0.1t}|G_a(t)|\dd t<0.903648<1.
\]
For $D(z)=z+\widehat{CG_a^3}(z)$, the analogue of Eq.~\eqref{eq:rouche-error} includes the additional covariance remainder. At $\sigma=1.25<3\alpha$, its total bound is below $3.363561\times10^{-5}$. Complete-contour enclosures certify exactly two roots in $\Re z\ge-1.25$, one inside each radius-$10^{-4}$ disk centered at $-1.0835402681\pm0.5847461866\ii$. The outer-contour margin exceeds $0.10136$, and the small-disk margin exceeds $3.12\times10^{-5}$. Noncompact exclusion uses weighted kernel norms, as in the static proof. The fixed drive consequently has
\[
 2.1668805362\le\lambda_B\le2.1672805362,\qquad
 4.3337610724\le\lambda_A\le4.3345610724,\qquad\lambda_A=2\lambda_B.
\]
The analytic domain $\Re z>-1.35$ and weighted derivative bounds justify inverse-Laplace shifting for both $G_a$ and $G_a'$. The global and pole enclosures use the same exact decimal reference, identified by its SHA256. These bounds certify the scalar equation and complement the numerical estimates obtained by continuum extrapolation.

The strict static margins also establish an open family of periodic examples. For fixed finite $\Omega$, $C_a\to1$ uniformly as $a\to0$. Causal solutions depend continuously on $a^2$ on each finite interval. The strict reference-resolvent and nonlinear-error inequalities persist in a neighborhood of zero, giving a uniform exponential majorant. Weighted $L^1$ convergence of $C_aG_a^3$ then follows and preserves the simple leading poles by Rouch\'e's theorem, together with the renewal margin. There exists $a_*>0$ for which all $0<a<a_*$ have the same strict rate ratio. An explicit enclosure would quantify the endpoint $a_*$ of this analytically established neighborhood.

The same derivation extends to a finite set of harmonics,
\[
 H(t)=\sqrt{w_0}H_0+\sum_{m=1}^L\sqrt{w_m}[\cos(m\Omega t)H_{m,c}+\sin(m\Omega t)H_{m,s}],
 \quad w_m\ge0,\quad\sum_{m=0}^Lw_m=1,
\]
whose covariance is $\sum_mw_m\cos(m\Omega u)$. The paired-root identity is unchanged. For this family of Gaussian all-to-all drives, the chosen weights determine the mixing condition and pole locations required by the rate theorem.

\section{Numerical solution, convergence, and independent checks}

The numerical implementation solves the scalar equation by a causal trapezoidal rule and the two-time equation by a causally restricted FFT/Picard scheme. An exact exponential change of variables retains relative precision for OTOCs as small as $10^{-55}$. An independent row-major Newton solver verifies the two-time diagonal on a smaller grid.

\begin{table}[h]
\caption{Leading Green-function pole $-\nu_h+\ii\omega_h$ from the discrete resolvent, main fixed drive $a=1/2$, $\Omega=4$, $x=1/2$, final time $30$. The extrapolated row gives the floating-point continuum estimate, complementing the certified intervals reported in the preceding section.}
\begin{tabular}{ccc}\toprule
$h$&$\nu_h$&$\omega_h$\\\midrule
0.05&1.082859230&0.585816409\\
0.025&1.083370105&0.585014148\\
0.0125&1.083497733&0.584813203\\
0.00625&1.083529635&0.584762942\\
$h\to0$&1.083540268&0.584746187\\\bottomrule
\end{tabular}
\end{table}

The discrete pole extraction uses the exact denominator of the trapezoidal recurrence,
\[
 D_h(z)=\frac2h\tanh\frac{zh}{2}+h\left[\sum_{n\ge0}C_a(nh)G_n^3e^{-znh}-\frac12\right],
\]
truncated only where the exponentially rescaled self-energy is negligible. The last three meshes are extrapolated in $h^2,h^4$. Static extrapolation gives $\nu\simeq1.260995609$, $\omega\simeq0.770141264$, and the table lists the corresponding Floquet values. The static and Floquet crossing times are approximately $0.813702$ and $0.894081848$, at signals $0.30647$ and $0.304344154$. Their initial separation is exactly $1/2$ in the limiting protocol.

The main Floquet curves reach $(F_A,F_B)\simeq(0.04645223,0.13123719)$ at the first strobe and $(4.7283\times10^{-5},0.00526613)$ at the second. The computed finest-grid norm is $\norm G_1\simeq1.5840621$, giving $x\norm G_1\simeq0.7920310$. The analogous static norm is approximately $1.3523731$. The main Floquet late form $e^{-2\nu_ht}[c_0+c_c\cos(2\omega_ht)+c_s\sin(2\omega_ht)]$ has coefficients $(2.91243134,-2.39780075,0.41810397)$, with a positive minimum about $0.47845119$. Relative fit residuals on $[12,21]$ and $[21,30]$ are about $9\times10^{-14}$ and $4\times10^{-15}$. These fits verify the predicted oscillatory form, complementing the independent pole enclosure.

Independent causal versus FFT solutions agree to physical error $2.8\times10^{-16}$ and relative diagonal error $3.6\times10^{-15}$ for the fixed drive. Changing the exponential rescaling from $1.0$ to $1.2$ changes the diagonal by less than $4.3\times10^{-15}$ relatively. The $q=2$ check $F_B=x$ has errors $1.30\times10^{-3},3.25\times10^{-4},8.12\times10^{-5}$ on three halving grids, displaying second-order convergence. At $x=1$, the residual of $f_1(t_1,t_2)=G(t_1-t_2)$ provides a direct check at the unscrambled separatrix, where forward discretization amplifies small numerical errors. The $\Omega=0$ limit agrees with the independent static solver to roundoff.

At fixed $\Omega=4$, $x=1/2$, amplitudes $a=0.4,0.5,0.6$ give, at $h=0.025$, $\nu_h=1.154783,1.083370,0.989031$ and $\norm G_1=1.48859,1.58411,1.72442$. All satisfy the numerical mixing margin and show the finite-contrast crossing. An auxiliary four-grid run at $a=1/\sqrt2$, $\Omega=1$ gives the same qualitative result. The higher-frequency main example was chosen because its first strobe still has a macroscopic signal.

\section{Probe growth and exact-diagonalization checks}

Differentiate Eq.~\eqref{eq:kb-sm} at $x=1$ and use $f_1(t_1,t_2)=G(t_1-t_2)$ to obtain the mean-size kernel
\begin{equation}
 m(t_1,t_2)=G(t_1)G(t_2)+(q-1)\int_0^{t_1}\!\dd u\int_0^{t_2}\!\dd v\,
 G(t_1-u)G(t_2-v)C_a(u-v)G(u-v)^{q-2}m(u,v).
\end{equation}
Its diagonal is $m_B(t)=\sum_ssP_s(t)$. Two-root factorization gives $m_A(t)=2m_B(t)$ because sizes add when label collisions are suppressed. Thus the early size-growth exponents coincide for the probes within each model. Three-mesh extrapolations yield $1.7535357$ for static SYK$_4$ and $1.52684645$ for the main Floquet model. Fits over $[6,10]$ and $[10,14]$ agree. The auxiliary drive has exponent $1.69548831$. These numerical operator-growth exponents characterize the size increase, while $2\nu$ and $4\nu$ determine the asymptotic OTOC decay. The growth equation was checked by an independent causal method (relative diagonal difference below $1.9\times10^{-14}$), a change of rescaling (below $1.6\times10^{-13}$), and the exact $q=2$ result $m=1$, with errors improving by four under each mesh halving. The large values of $m$ at late integration times describe the limit $M\to\infty$ taken first. At finite size the dilute-growth curve applies in the regime $m(t)\ll M$.

For an independent finite-size check, we construct $U_F$ in a physical fermion-parity block with a convergent midpoint Strang scheme and compare against direct midpoint matrix exponentiation. The principal sizes $M=14,18,22$ have block dimensions $64,256,1024$. For these odd numbers of complex fermions, the SYK antiunitary symmetry exchanges the two parity blocks, giving a resolved spectrum within each block. We diagonalize one block and form circular consecutive quasienergy-spacing ratios $r_n=\min(s_n,s_{n+1})/\max(s_n,s_{n+1})$.

\begin{table}[h]
\caption{Finite-size Floquet checks at $a=1/2$, $\Omega=4$. Uncertainties are standard errors over independent quenched triples. The $M=22$ row reports a single realization, and ensemble standard errors accompany the sizes with multiple samples.}
\begin{tabular}{rrrrr}\toprule
$M$&Samples&Full-zone $\langle r\rangle$&Central 80\%&Relative change of $H_0$\\\midrule
14&24&$0.57656\pm0.00749$&0.59472&0.433\\
18&8&$0.59846\pm0.00769$&0.60561&0.520\\
22&1&0.59896&0.59694&0.580\\\bottomrule
\end{tabular}
\end{table}

Independent random-matrix references give CUE $\langle r\rangle=0.60284\pm0.00372$ and Poisson $0.38411\pm0.00412$. At $M=14$ the occupied phase span is about $4.56<2\pi$, producing the zone-edge bias visible in the full-zone and central-window comparison. The relative Hilbert-Schmidt change of $H_0$ after one period demonstrates that the drive exchanges the original static energy. At $M=18$, the propagator differences at 64, 128, and 256 steps shrink by approximately four, as expected for second-order integration. Direct operator expansion at $M=14$ gives average sizes for $(Z_0,\gamma_0)$ of $(2,1)$ initially, $(5.673,4.089)$ after one period, and $(6.940,6.609)$ after two periods, near $M/2=7$. These constitute concrete finite-size evidence for growth of both probes. Level statistics and operator sizes support chaotic interacting dynamics at the tested sizes. The large-$M$ equations and scalar spectral conditions establish the asymptotic decay rates in the thermodynamic limit.

\end{document}